\documentclass[journal]{IEEEtran}
\usepackage[utf8]{inputenc}
\usepackage[T1]{fontenc}
\usepackage{cite}
\usepackage{amsmath,amssymb,amsfonts,mathtools}
\usepackage{graphicx}
\usepackage{textcomp}
\usepackage{xcolor}
\usepackage{booktabs}
\usepackage{tikz}
\usetikzlibrary{angles,arrows.meta,calc}
\makeatletter
\let\NAT@parse\undefined
\makeatother
\usepackage[colorlinks=true,linkcolor=blue!60!black,citecolor=green!40!black,
urlcolor=blue!60!black]{hyperref}

\newtheorem{assumption}{Assumption}
\newtheorem{definition}{Definition}
\newtheorem{lemma}{Lemma}
\newtheorem{theorem}{Theorem}
\newtheorem{remark}{Remark}
\newtheorem{proposition}{Proposition}
\newtheorem{corollary}{Corollary}
\newenvironment{pf}{\par\noindent\textit{Proof:} }{\par}
\newcommand{\qed}{\hfill$\square$}

\newcommand{\R}{\mathbb{R}}
\newcommand{\col}{\operatorname{col}}
\newcommand{\rank}{\operatorname{rank}}
\newcommand{\im}{\operatorname{im}}
\newcommand{\diag}{\operatorname{diag}}
\newcommand{\Ke}{\mathcal{K}^{\mathrm{e}}}
\newcommand{\Kr}{\mathcal{K}^{\mathrm{r}}}

\begin{document}
\title{A Geometric Theory of Inconsistent Measurements in Distributed Formation Control}

\author{\centerline{H\'ector Garc\'ia de Marina}%
\thanks{This work was supported by the ERC Starting Grant iSwarm (101076091).}%
\thanks{The author is with the Department of Computer Engineering, Automation
and Robotics, and the Institute of Mathematics of Granada, University of
Granada, Granada, Spain (e-mail: hgdemarina@ugr.es).}%
}

\maketitle

\begin{abstract}
Distributed formation controllers assume that neighboring agents perceive the
same geometry between them. Constant biases in onboard sensors, such as range
offsets or misaligned compasses, break this assumption, and the formation
converges to a distorted shape that keeps moving. This effect has been studied
one controller at a time, with analyses and compensations tailored to each case.
We present a feature-agnostic theory that explains why formation controllers
based on distances, bearings, displacements, or angles all fail in the same way,
and what a compensation really needs. We describe a controller through the
copies of the geometric constraints that each agent measures with its own
sensors, and we show that the motion does not come from inaccurate sensors but
from sensors that disagree with each other: the redundancy of the copies is both
the origin of the motion and what makes the biases observable. The formation
moves along its rigid motions, and biased bearing-based formations may collapse
in finite time. Local estimators driven by the errors that the agents already
measure, without any communication, stop the formation if they are fast enough
and the formation that remains after removing the estimating copies is stable;
for displacement-based control the convergence is global. The formation then
stops at the shape perceived by the sensors whose copies are not estimating,
which is the desired one when these sensors are unbiased, and the estimates
converge to the biases of the estimating sensors relative to them, which is all
that can be observed without an external reference. We give a constructive rule
to choose the estimating agents, and we show that estimators driven by the
agents' velocities always stop the formation but can identify at most as many
biases as rigid motions. Simulations illustrate the four controllers.
\end{abstract}


\section{Introduction}
\label{sec: intro}

\IEEEPARstart{R}{obot} swarms can display geometric shapes by controlling local
geometric relations between neighboring robots, such as distances, bearings,
relative positions, or angles
\cite{oh2015survey,anderson2008rigid,zhao2016bearing,chen2021angle}. Distributed
formation controllers achieve this objective with only local measurements and
without communication. However, these controllers rely on a subtle assumption,
namely, that two neighboring robots perceive the same geometric relation between
them. In practice, each robot measures with its own onboard sensors, and these
sensors are biased, e.g., range sensors with different offsets or compasses with
different misalignments.

Such inconsistencies have dramatic consequences. In distance-based formations, a
mismatch in the prescribed or measured distances leads to a distorted shape that
follows a circular orbit in the plane
\cite{belabbas2012robustness,mou2016undirected}, or a helix in space
\cite{sun2017rigid,helmke2014geometrical}. In displacement-based formations,
misaligned compasses or different scale factors lead to a distorted shape that
drifts \cite{meng2016formation,demarina2021maneuvering}. Conversely, these
motions can be exploited on purpose to maneuver the formation by designing
mismatches \cite{demarina2016distributed,chen2022maneuvering}.

The compensation of these inconsistencies has been addressed with local
estimators in distance-based formations
\cite{demarina2013controlling,demarina2015controlling,demarina2018taming}. One
agent per edge, the \emph{estimating agent}, runs an estimator of the mismatch,
and the formation converges to the desired shape without undesired motions.
However, these solutions are tailored to distance-based control, and the choice
of the estimating agents relies on particular constructions. More generally, the
effect of the inconsistencies has been studied one controller at a time, each
with its own analysis. It is not clear why all these controllers fail in the
same way, which ingredients of a compensation are essential, how to transfer
them to other formation controllers, and what cannot be achieved without
communication.

In this paper, we answer these questions with a feature-agnostic theory of
inconsistent measurements, and of their compensation, in formation controllers
based on local geometric constraints. The key idea is to look at the \emph{copies} of the constraints, i.e., the
constraints as measured by each agent with its own sensor. For example, a
distance-based controller has two copies per edge, one at each of its agents,
whereas the angle-based controller in \cite{chen2021angle} has one copy per
angle, held by its apex. There are four main contributions in this paper.
Firstly, we show that the undesired motion does not come from inaccurate sensors
but from sensors that disagree with each other: it originates from the
redundancy of the copies, which is also what makes the biases observable. We
characterize the steady-state motion along the rigid motions of the formation;
in particular, biased bearing-based formations may collapse in finite time. Secondly, we
analyze \emph{error-driven} estimators that only use the error that each agent
already measures. At the steady state, the formation behaves as the
\emph{regulating structure} that remains after removing the estimating copies,
and we give conditions on this structure that are necessary for the exact
compensation, and sufficient when the estimators are fast enough; for
displacement-based control the convergence is global. Thirdly, we provide a
constructive rule to choose the estimating copies, which does not depend on the
geometric feature. Fourthly, we show that
\emph{velocity-driven} estimators always stop the formation, but they can
identify at most as many biases as rigid motions of the formation. The results
in \cite{demarina2015controlling} for constant disagreements become corollaries,
we explain why velocity-driven estimators only recover triangles and tetrahedra
\cite{demarina2018taming}, and none of the estimators requires communication.

The estimators themselves are classical tools: the error-driven estimator is a
washout filter, so that an estimating copy only acts during the transients, and
the velocity-driven estimator is a gradient adaptive law
\cite{ioannou1996robust}. The contribution lies in the structural conditions,
which do not depend on the geometric feature, and in what they reveal about the
information that the motion of the formation carries about the biases. Let us
also state what the theory does not do. Without an external reference, the
true shape is not observable: the compensated formation stops at the shape
perceived by the sensors whose copies keep acting at the steady state, which is
the desired one when these sensors are unbiased, and the estimates converge to
the biases of the estimating sensors relative to them; no distributed scheme can
do better. The convergence results are for initial conditions close to the
desired shape, except for displacement-based control, where they hold globally,
and the biases are constant. The offsets capture the imperfections that enter
the measured features, which are the common ones: biases and scale errors of
range, bearing, and angle sensors, mismatched target values, and misaligned
frames in bearing- and displacement-based control. A misaligned direction sensor
that only rotates the control action of the distance- or angle-based laws
creates no inconsistency and needs no compensation. Finally, since the
compensated formation ends where the
non-estimating copies alone would take it, one may ask why the redundant copies
are kept at all. The redundancy makes the biases observable, so that the
estimates calibrate the sensors relative to each other without communication,
which a directed law can never do; the undirected laws keep the gradient
structure of their nominal analyses, which the velocity-driven estimators
exploit; and all the copies act during the transients.

The rest of the paper is organized as follows. Section \ref{sec: copies}
introduces the constraint copies and the formation controllers of interest as
instances. Section \ref{sec: inconsistency} characterizes the inconsistency.
Sections \ref{sec: error} and \ref{sec: selection} analyze the error-driven
estimators and the choice of the estimating copies, and Section
\ref{sec: velocity} the velocity-driven estimators. Section \ref{sec: sim}
presents simulations and Section \ref{sec: conc} concludes the paper.

\begin{table*}[t]
\centering
\caption{Constraint copies and inconsistencies of formation controllers in the
plane ($r$ for minimal graphs).}
\label{tab: instances}
\footnotesize
\resizebox{\textwidth}{!}{%
\begin{tabular}{@{}llllccll@{}}
\toprule
Controller & Feature $\varphi_c$ & Copies & Gain $\Gamma_a$ &
$d_T$ & $r$ & Sensor imperfection $\to\mu_a$ & Without estimators\\
\midrule
Distance \cite{krick2009stabilisation} & $\|z_k\|$ & both ends &
$b_{ik}z_k/\|z_k\|$ & 3 & $|\mathcal{E}|$ & range offset $b_i\to
b_i$ & distortion, drift, rotation\\
Bearing \cite{zhao2016bearing} & $z_k/\|z_k\|$ & both ends & $b_{ik}P_{g_k}$ &
3 & $|\mathcal{E}|$ & heading $R_i\to(I_m-R_i)g_k^*$ &
distortion, drift, scaling\\
Displacement \cite{oh2015survey} & $z_k$ & both ends & $b_{ik}I_m$ & 2
& $2|\mathcal{E}|$ & heading $R_i\to(I_m-R_i)z_k^*$, offset $c_i\to c_i$ &
distortion, drift\\
Angle \cite{chen2021angle} & angle $\alpha$ at $i$ & apex & $u_{ij}+u_{ik}$ &
4 & $1$ & calibration $\delta_i\to\delta_i$ &
distortion, drift, rotation, scaling\\
\bottomrule
\end{tabular}}
\end{table*}

\section{Formation control with constraint copies}
\label{sec: copies}

\subsection{Notation}
Given a matrix $A$, we define $\overline A := A\otimes I_m$, where $\otimes$
denotes the Kronecker product and $I_m$ the $m$-dimensional identity matrix. We
denote by $\col(\cdot)$ the column vector stacking its arguments, by $\ker A$
and $\im A$ the kernel and the image of $A$, and by $\mathbf{1}_n\in\R^n$ the
all-one vector. For a unit vector $g\in\R^m$ we define $P_g := I_m - gg^\top$.
Given a square matrix $A$ and a subspace $T\subseteq\ker A$, we say that $-A$ is
\emph{Hurwitz modulo} $T$ if $\ker A = T$, the zero eigenvalue of $A$ is
semisimple, and all the other eigenvalues of $A$ have positive real part.

\subsection{Constraints, copies and controllers}
We consider $n$ agents with positions $p_i\in\R^m$,
$i\in\mathcal{V}:=\{1,\dots,n\}$, stacked in $p\in\R^{mn}$, and dynamics $
\dot p_i = u_i$. A formation is specified by a set of \emph{constraints}
$\mathcal{C}$. Each $c\in\mathcal{C}$ involves a set of agents
$\mathcal{V}_c\subseteq\mathcal{V}$ through a smooth \emph{feature}
$\varphi_c(p)\in\R^{q_c}$, e.g., the distance or the bearing between two agents,
or the angle subtended at one agent by two neighbors, and has a target value
$\varphi_c^*$.

\begin{definition}
A \emph{copy} is a pair $a = (i,c)$ with $c\in\mathcal{C}$ and
$i\in\mathcal{V}_c$, meaning that agent $i$ measures $\varphi_c$ with its own
sensor and acts on it. We denote by $\mathcal{K}$ the set of copies, by
$\mathcal{K}_i$ the copies of agent $i$, and by $i(a)$ and $c(a)$ the agent and
the constraint of the copy $a$.
\end{definition}

Each agent $i$ implements
\begin{equation}
u_i = -\sum_{a\in\mathcal{K}_i}\Gamma_a(p)\,\tilde e_a, \quad \tilde e_a :=
\varphi_{c(a)}(p) - \varphi^*_{c(a)} + \mu_a, \label{eq: control}
\end{equation}
where $\Gamma_a(p)\in\R^{m\times q_{c(a)}}$ is the \emph{gain} of the copy and
$\mu_a\in\R^{q_{c(a)}}$ is the constant offset with which agent $i$ perceives
the constraint; for perfect sensors $\mu_a = 0$. Let us stack $F(p) :=
\col(\varphi_{c(a)}(p))_{a\in\mathcal{K}}\in\R^{Q}$, and $F^*$ and $\mu$ in the
same order, and let $\Gamma(p)\in\R^{mn\times Q}$ have the block $(i,a)$ equal
to $\Gamma_a(p)$ if $a\in\mathcal{K}_i$, and zero otherwise. Then the closed
loop is
\begin{equation}
\dot p = -\Gamma(p)\big(F(p) - F^* + \mu\big). \label{eq: cl}
\end{equation}
We say that the controller is a \emph{gradient law} if $\Gamma_a = w_a G_a^\top$
with $G_a := \partial\varphi_{c(a)}/\partial p_{i(a)}$ and $w_a > 0$. If all the
agents of each constraint hold a copy with the same constant weight, then
(\ref{eq: cl}) with $\mu = 0$ is the gradient descent of $V(p) :=
\frac{1}{2}\sum_c w_c\|\varphi_c(p)-\varphi_c^*\|^2$.

\subsection{Rigid motions and redundancy}
Let $\mathcal{S}$ be the group of transformations of $\R^m$, applied to all the
agents at once, that leave every feature invariant, i.e., translations,
rotations, and/or scalings. Let $p^*$ satisfy $F(p^*) = F^*$, so that the
formation is at the desired shape if $p\in\mathcal{P}^* := \mathcal{S}\cdot
p^*$. We denote by $T$ the tangent space of $\mathcal{P}^*$ at $p^*$, i.e., the
\emph{rigid motions} of the formation, and by $d_T$ its dimension. With $J(p) :=
\partial F/\partial p$ we define
\begin{equation}
H(p) := \Gamma(p)J(p), \label{eq: H}
\end{equation}
so that the linearization of (\ref{eq: cl}) with $\mu = 0$ at $p^*$ is
$\dot{\delta p} = -H(p^*)\delta p$. Since $F$ is constant along $\mathcal{P}^*$,
we have $T\subseteq\ker H(p^*)$. From now on, $\Gamma$, $J$ and $H$ without
argument are evaluated at $p^*$.

\begin{assumption}
\label{as: nominal}
The matrix $-H$ is Hurwitz modulo $T$.
\end{assumption}

Assumption \ref{as: nominal} is the standard condition for the local exponential
stability of the desired shape with perfect sensors, e.g., infinitesimal
rigidity for distance-based control \cite{krick2009stabilisation}. Under
Assumption \ref{as: nominal} there is a projector $\Pi$ onto $\ker H = T$ along
$\im H$, and $\rank H = mn - d_T$. We define the \emph{redundancy} of the copies
and their \emph{twist rank} as
\begin{equation}
r := \sum_{a\in\mathcal{K}}\rank\Gamma_a - (mn - d_T), \quad r_\mathcal{S} :=
\rank\Gamma - (mn-d_T).
\label{eq: twist rank}
\end{equation}
Note that $\im H\subseteq\im\Gamma$, hence $0\leq r_\mathcal{S}\leq\min\{r,
d_T\}$. The redundancy $r$ counts the copies in excess to fix the shape, and
$r_\mathcal{S}$ counts the independent directions in which inconsistent copies
can push the formation along its rigid motions. They differ when a single agent
holds redundant copies, since the agent resolves such a redundancy with a static
compromise.

\subsection{Instances and sensor imperfections}
\label{sec: instances}
\begin{figure}[t]
\centering
\begin{tikzpicture}[>={Stealth[length=1.5mm]}]
\begin{scope}
\coordinate (v1) at (1.0000,0.0000);
\coordinate (v2) at (0.6235,0.7818);
\coordinate (v3) at (-0.2225,0.9749);
\coordinate (v4) at (-0.9010,0.4339);
\coordinate (v5) at (-0.9010,-0.4339);
\coordinate (v6) at (-0.2225,-0.9749);
\coordinate (v7) at (0.6235,-0.7818);
\foreach \s/\t in {v1/v4, v1/v3, v4/v3, v1/v2, v3/v2, v1/v7, v4/v7, v4/v5,
v7/v5, v5/v6, v7/v6} \draw[->, thick, shorten >=1.6pt] (\s) -- (\t);
\foreach \P in {v1,v2,v3,v4,v5,v6,v7} \filldraw (\P) circle (1.4pt);
\node at (1.280,0.000) {\small $1$}; \node at (0.798,1.001) {\small $2$}; \node
at (-0.285,1.248) {\small $3$}; \node at (-1.153,0.555) {\small $4$}; \node at
(-1.153,-0.555) {\small $5$}; \node at (-0.285,-1.248) {\small $6$}; \node at
(0.798,-1.001) {\small $7$};
\node at (0,-1.68) {\small (a)};
\end{scope}
\begin{scope}[xshift=3.3cm]
\coordinate (v1) at (1.0000,0.0000);
\coordinate (v2) at (0.6235,0.7818);
\coordinate (v3) at (-0.2225,0.9749);
\coordinate (v4) at (-0.9010,0.4339);
\coordinate (v5) at (-0.9010,-0.4339);
\coordinate (v6) at (-0.2225,-0.9749);
\coordinate (v7) at (0.6235,-0.7818);
\coordinate (c) at (0,0);
\foreach \s/\t in {v1/v2, v1/v3, v1/v5, v1/v7, v1/c, v2/v3, v2/c, v3/v4, v3/v5,
v3/c, v4/v5, v4/c, v5/v6, v5/v7, v5/c, v6/v7, v6/c, v7/c} \draw[gray] (\s) --
(\t);
\pic[draw, thick, angle radius=4mm] {angle = v3--v1--v5};
\pic[draw, thick, angle radius=4mm] {angle = v5--v3--v1};
\pic[draw, thick, angle radius=4mm] {angle = v1--v5--v3};
\pic[draw, thick, angle radius=3mm] {angle = v1--c--v3};
\pic[draw, thick, angle radius=3mm] {angle = v3--c--v5};
\pic[draw, thick, angle radius=2.5mm] {angle = v1--v7--c};
\pic[draw, thick, angle radius=2.5mm] {angle = c--v7--v5};
\pic[draw, thick, angle radius=2.5mm] {angle = c--v2--v1};
\pic[draw, thick, angle radius=2.5mm] {angle = v3--v2--c};
\pic[draw, thick, angle radius=2.5mm] {angle = c--v4--v3};
\pic[draw, thick, angle radius=2.5mm] {angle = v5--v4--c};
\pic[draw, thick, angle radius=2.5mm] {angle = c--v6--v5};
\pic[draw, thick, angle radius=2.5mm] {angle = v7--v6--c};
\foreach \P in {v1,v2,v3,v4,v5,v6,v7} \filldraw (\P) circle (1.4pt);
\filldraw (c) circle (1.4pt);
\node at (1.280,0.000) {\small $1$}; \node at (0.798,1.001) {\small $2$}; \node
at (-0.285,1.248) {\small $3$}; \node at (-1.153,0.555) {\small $4$}; \node at
(-1.153,-0.555) {\small $5$}; \node at (-0.285,-1.248) {\small $6$}; \node at
(0.798,-1.001) {\small $7$};
\node[fill=white, inner sep=0.5pt] at (0.07,-0.30) {\small $8$};
\node at (0,-1.68) {\small (b)};
\end{scope}
\end{tikzpicture}
\caption{Copies in the simulations. (a) Edge-based controllers on the heptagon:
each edge has two copies, and the tail of the arrow is the agent holding the
estimating copy. (b) Angle-based controller on the heptagon with a center agent
$8$: each angle has one copy at its apex, and the estimating copy is the angle
of the base triangle $\{1,3,5\}$ at agent $1$.}
\label{fig: copies}
\end{figure}
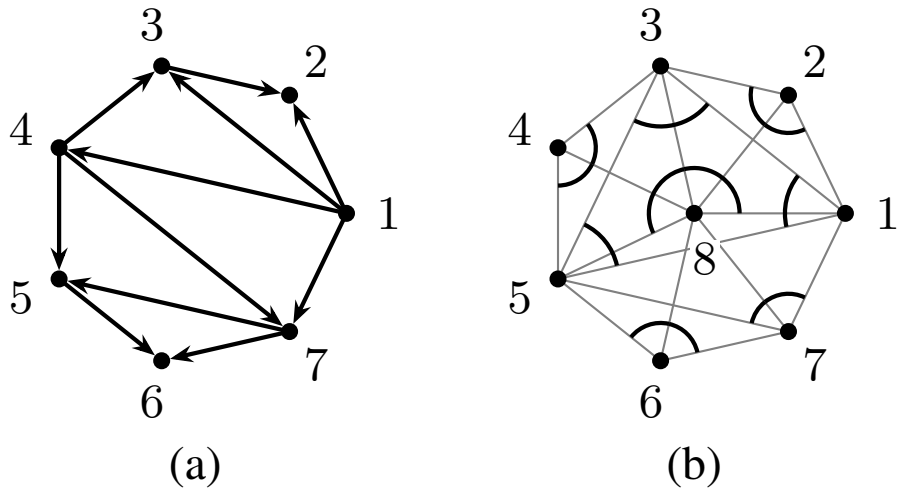

We consider that each agent carries one sensor with a constant imperfection, and
it uses this sensor for all its copies. Table \ref{tab: instances} summarizes
how these imperfections become the offsets $\mu_a$ in the following formation
controllers actuating in the plane, and Fig. \ref{fig: copies} shows the \emph{copies} that we use in Section \ref{sec: sim}.

The distance-, bearing-, and displacement-based controllers are
\emph{edge-based}: the constraints are the edges $\mathcal{E}_k =
(\mathcal{E}_k^{\text{tail}}, \mathcal{E}_k^{\text{head}})$ of a graph, oriented
arbitrarily, and every edge has two copies, one at each of its agents. We denote
by $B$ the incidence matrix, with $b_{ik} = +1$ $(-1)$ if $i$ is the tail (head)
of $\mathcal{E}_k$ and zero otherwise, and by $z = \overline B^\top p$ the
stacked relative positions.

\emph{Distance-based control.} The feature is $\varphi_k = \|z_k\|$ with the
gradient gains $\Gamma_{(i,k)} = b_{ik}z_k/\|z_k\|$, or $\varphi_k = \|z_k\|^2$
with $\Gamma_{(i,k)} = 2b_{ik}z_k$ \cite{krick2009stabilisation}. The rigid
motions are translations and rotations, $d_T = m(m+1)/2$, and Assumption
\ref{as: nominal} is infinitesimal rigidity
\cite{anderson2008rigid,krick2009stabilisation}; for minimally rigid graphs $r =
|\mathcal{E}|$. A range offset $b_i$ of agent $i$ gives exactly the constant
offset $\mu_a = b_i$ for $\varphi_k = \|z_k\|$, and the static distortion $\mu_a
= 2b_i\|z_k\| + b_i^2$ for $\varphi_k = \|z_k\|^2$.

\emph{Bearing-based control.} The feature is $g_k := z_k/\|z_k\|$ and
$\Gamma_{(i,k)} = b_{ik}P_{g_k}$ is the bearing-only law in
\cite{zhao2016bearing}, for which the agents need a common orientation. The
rigid motions are translations and scalings, $d_T = m+1$, and Assumption
\ref{as: nominal} is infinitesimal bearing rigidity \cite{zhao2016bearing}; for
minimally bearing rigid graphs in the plane $r = |\mathcal{E}|$. If the frame of
agent $i$ is rotated by $R_i$, then $\dot p_i = R_i\big(-\sum P_{R_i^\top
g}g^*\big) = -\sum P_g R_ig^*$, i.e., the agent targets $R_ig^*$ and $\mu_a =
(I_m - R_i)g^*$.

\emph{Displacement-based control.} The feature is $z_k$ and $\Gamma_{(i,k)} =
b_{ik}I_m$ \cite{oh2015survey}. The rigid motions are translations, $d_T = m$,
and Assumption \ref{as: nominal} is the connectivity of the graph; for trees $r
= m|\mathcal{E}|$. A rotated frame gives $\mu_a = (I_m-R_i)z^*$, i.e.,
mismatched compasses \cite{meng2016formation}, and a relative-position sensor
with a constant offset $c_i$ gives $\mu_a = c_i$.

\emph{Angle-based control.} In \cite{chen2021angle}, agent $i$ measures the unit
vectors $u_{ij}, u_{ik}$ towards two neighbors and the interior angle $\alpha =
\arccos(u_{ij}^\top u_{ik})$, and implements $u_i = -(\alpha -
\alpha^*)(u_{ij}+u_{ik})$. Hence an angle has one copy, held by its apex, with
$\Gamma_a = u_{ij} + u_{ik}$. The rigid motions are translations, rotations, and
scalings, i.e., $d_T = 4$ in the plane, and Assumption \ref{as: nominal} holds
under the conditions in \cite{chen2021angle}. In \cite{chen2021angle}, three
agents form a \emph{base triangle} and each controls its interior angle; the
other agents are added one at a time, and each new agent $i$ controls the angles
$\angle j\,i\,k$ and $\angle k\,i\,l$ with three agents $j,k,l$ already added,
which fix its relative position. Hence $r = 1$: the base angles add up to $\pi$,
and only two of them are needed. Since angles do not depend on the orientation
of the frames, the relevant imperfection is the calibration of the bearing
sensor, e.g., an offset $\delta_i$ in the angles measured by agent $i$, which
gives $\mu_a = \delta_i$, or a scale error $\epsilon_i$, which gives the static
distortion $\mu_a = \epsilon_i\alpha$ (see Remark \ref{rem: biased}).

\begin{remark}[Scope of the imperfections]
\label{rem: scope}
A sensor imperfection enters (\ref{eq: cl}) through the feature, through the
gain, or through both. Table \ref{tab: instances} covers the first case:
offsets and static distortions of range, bearing, and angle sensors, mismatched
target values, and, for the bearing- and displacement-based laws, the
misalignment of the frame in which the relative measurement is taken, where the
rotation of the gain cancels out and only a feature offset remains. A scale
error $s_i>0$ of a relative-position sensor also fits: it multiplies the gain of
agent $i$ by $s_i$, which does not affect the stability of the regulating
structure, and shifts the target to $\mu_a = (I_m - R_i/s_i)z_k^*$. The
remaining case is a misalignment $R_i$ that only rotates the direction along
which agent $i$ acts, $\Gamma_a\to R_i\Gamma_a$: the direction $z_k/\|z_k\|$ of
the distance-based law, whose range sensor is not affected, and the bisector
$u_{ij}+u_{ik}$ of the angle-based law, whose interior angle, being the
difference of two bearings taken with the same sensor, is not affected either.
Such a rotation creates no inconsistency: the copy errors still vanish at the
desired shape, which remains an equilibrium, and only its stability is at
stake. For the distance-based gradient law, $\dot V =
-\sum_i\nabla_{p_i}V^\top R_i\nabla_{p_i}V\leq-\min_i\cos\theta_i\|\nabla
V\|^2$ for misalignments $\theta_i$ below $90$ degrees, so the desired shape
keeps its local exponential stability without any compensation, in agreement
with the relaxed motion requirements of \cite{bishop2015distributed}; for the
angle-based law, which is not a gradient flow, the stability persists at least
for small misalignments by the continuity of the linearization in $R_i$, e.g.,
the heptagon design in Fig. \ref{fig: copies} converges with misalignments of
up to $60$ degrees. What the theory does not cover are imperfections that
vary in time, such as noise or drifting biases, and imperfections of the
actuation, which are not measurement inconsistencies.
\end{remark}

\section{Inconsistent measurements}
\label{sec: inconsistency}
For the four presented controllers, the right-hand side $X_\mu(p)$ of (\ref{eq: cl})
satisfies $X_\mu(g\cdot p) = \rho(g)X_\mu(p)$ for all $g\in\mathcal{S}$, where
$\rho(g)$ applies the rotational part of $g$, since the features are invariant,
the offsets are constant, and the gains rotate with the formation and are
invariant to translations and scalings. We write a rigid motion $g\in\mathcal{S}$
as $p\mapsto sRp + \mathbf{1}_n\otimes t$, with the rotation $R$ acting on every
agent, and $s = 1$ if $\mathcal{S}$ has no scalings. A vector $w$ tangent to
the orbit $\mathcal{S}\cdot p$ at $p$, with $p$ centered at its centroid,
decomposes uniquely as $w = a\,p + \Omega p + \mathbf{1}_n\otimes v$,
and we call $a$, $\Omega$, and $v$ its scaling, rotation, and translation
components, with $a = 0$ if $\mathcal{S}$ has no scalings.

\begin{proposition}
\label{pro: inconsistency}
Let Assumption \ref{as: nominal} hold and let $\mu$ be constant and sufficiently
small. Then the formation converges locally to a distorted shape
$\mathcal{S}\cdot p_\mu$, with $p_\mu = p^* + O(\|\mu\|)$, along which it moves
as $p(t) = g(t)\cdot p_\mu$ with body velocities $\dot s = a$, $sR^\top\dot R =
\Omega$, and $R^\top\dot t = v$, where $a$, $\Omega$, and $v$ are the components
of
\begin{equation}
v_\mu = -\Pi\Gamma\mu + O(\|\mu\|^2) \label{eq: twist}
\end{equation}
at $p_\mu$. The shape is static for every $\mu$ if and only if the twist rank $r_\mathcal{S} =
0$.
\end{proposition}

\begin{pf}
Since $\ker\Pi = \im H\subseteq\im\Gamma$, we have $\Pi\Gamma = 0$ if and only
if $\rank\Gamma = mn - d_T$, i.e., $r_\mathcal{S}=0$ according to \eqref{eq: twist rank}. Near $\mathcal{P}^*$,
every $p$ can be written uniquely as $p = g\cdot\sigma$ with $g\in\mathcal{S}$
and $\sigma$ in the slice $\Sigma := p^* + \im H$, which is transversal to the
orbits of $\mathcal{S}$. Let $\Pi_\sigma$ be the projector onto the tangent
space of the orbit $\mathcal{S}\cdot\sigma$ at $\sigma$ along $\im H$, so that
$\Pi_{p^*} = \Pi$ and $\Pi_\sigma = \Pi + O(\|\sigma - p^*\|)$. From $\dot p =
X_\mu(g\cdot\sigma) = \rho(g)X_\mu(\sigma)$, the slice variable satisfies
$\dot\sigma = (I-\Pi_\sigma)X_\mu(\sigma)/s$, where $s$ is the scale factor of
$g$, and the body velocities of $g$ are the components of $\Pi_\sigma
X_\mu(\sigma)$ in the generators of $\mathcal{S}$ at $\sigma$, centered at its
centroid. Write $\sigma = p^*+\delta$ with $\delta\in\im H$. Since $\Pi H = 0$,
we have $(I-\Pi_\sigma)X_\mu(\sigma) = -H\delta - (I-\Pi)\Gamma\mu +
O(\|\delta\|^2 + \|\mu\|\|\delta\|)$, and $-H$ is invertible on $\im H$ under
Assumption \ref{as: nominal}. The implicit function theorem gives a unique
$\delta_\mu = O(\|\mu\|)$ with $(I-\Pi_\sigma)X_\mu(\sigma) = 0$ at $p_\mu :=
p^*+\delta_\mu$, which is an exponentially stable equilibrium of the slice
dynamics in the time $\int dt/s$, since the linearization is $-H$ on $\im H$ up
to $O(\|\mu\|)$. Hence the solutions converge locally to the orbit
$\mathcal{S}\cdot p_\mu$, where the velocity is $X_\mu(p_\mu) =
\Pi_{p_\mu}X_\mu(p_\mu) = -\Pi\Gamma\mu + O(\|\mu\|^2)$. Finally, on the orbit
$p(t) = g(t)\cdot p_\mu$ and $\dot p = \rho(g)X_\mu(p_\mu)$; decomposing
$X_\mu(p_\mu) = a\,p_\mu + \Omega p_\mu + \mathbf{1}_n\otimes v$ into the
generators of scaling, rotation, and translation, with $p_\mu$ centered at its
centroid and $\Omega$ acting on every agent, and matching with $\dot p =
\dot sRp_\mu + s\dot Rp_\mu + \mathbf{1}_n\otimes\dot t$ gives $\dot s = a$,
$sR^\top\dot R = \Omega$, and $R^\top\dot t = v$.
\qed\end{pf}

The body velocities in Proposition \ref{pro: inconsistency} are constant up to
the scale. Hence the formation follows a screw motion if $\mathcal{S} = SE(m)$,
a drift if $\mathcal{S}$ consists of translations, and a drift with a scale that
changes linearly in time if $\mathcal{S}$ contains the scalings, with an angular
velocity, if any, that decays as $1/s$. If $r_\mathcal{S}>0$, the formation
moves for every $\mu$ with $\Pi\Gamma\mu\neq 0$.

The motion is caused by the inconsistency of the offsets, not by their size. If
the perceived targets are those of some shape $p'$, i.e., $F(p') = F^* - \mu$,
then $\mathcal{S}\cdot p'$ consists of equilibria of (\ref{eq: cl}) and the
formation is static: every agent measures wrongly, but all of them are wrong
about the same shape. Likewise, if (\ref{eq: cl}) with $\mu = 0$ is the
gradient descent of $V$ and the agents of each constraint perceive the same
offset, $\mu_a = \nu_{c(a)}$, then (\ref{eq: cl}) is the gradient descent of
$V$ with the targets $\varphi_c^* - \nu_c$, whether or not these are
realizable, and a gradient flow has no persistent motion. What moves the
formation is therefore that neighbors measure unequally: two agents of an edge
with the same range offset do not move it, whereas one accurate agent and one
biased agent may. In the angle-based law, with one copy per constraint, the
inconsistency is between constraints instead: the three biased angles of the
base triangle are not those of any triangle unless the biases add up to zero.

\begin{corollary}
\label{cor: classical}
Proposition \ref{pro: inconsistency} recovers the circular orbits
\cite{belabbas2012robustness,mou2016undirected} and the helices
\cite{sun2017rigid} of distance-based formations with mismatches, the drift of
displacement-based formations with mismatched compasses or scale factors
\cite{meng2016formation,demarina2021maneuvering}, and the maneuvers of
angle-based formations with designed mismatches \cite{chen2022maneuvering}. A
bearing-based formation drifts with a scale that changes linearly; if it
shrinks, the agents collide in finite time.
\end{corollary}

\begin{remark}
\label{rem: redundancy}
Every law in Table \ref{tab: instances} has a directed version, where only one
agent of each edge holds a copy. If the constraints are not redundant, e.g., in
minimally rigid distance-based or leader-follower formations, then $r =
r_\mathcal{S} = 0$ and biased sensors only distort the formation statically;
however, no agent can detect its own bias either. What matters is the redundancy
and not the directedness: the angle-based law has one copy per constraint, but
its base triangle gives $r = 1$, and directed laws with redundant constraints
also move, e.g., a displacement-based directed cycle drifts with the average of
the offsets. Redundancy is both the origin of the undesired motion and what
makes the biases observable.
\end{remark}

\section{Error-driven estimators}
\label{sec: error}

\subsection{Estimating and regulating copies}
We split the copies into \emph{estimating} copies $\Ke$ and \emph{regulating}
copies $\Kr$. For every $a\in\Ke$, agent $i(a)$ runs the estimator
\begin{equation}
\dot{\hat\mu}_a = \kappa_a\big(\tilde e_a - \hat\mu_a\big), \quad \kappa_a > 0,
\label{eq: est}
\end{equation}
and uses $\tilde e_a - \hat\mu_a$ instead of $\tilde e_a$ in
(\ref{eq: control}). Here $\tilde e_a$ is the error as agent $i(a)$ perceives
it, namely the reading of its own sensor compared with its target, offset
included: the agent has no separate access to $\varphi_{c(a)}(p) -
\varphi^*_{c(a)}$ and $\mu_a$, and (\ref{eq: est}) only processes the signal
that it already computes for its control action, so no communication is needed.
Note that
$\tilde e_a - \hat\mu_a$ is the output of the high-pass filter
$\frac{s}{s+\kappa_a}$ driven by $\tilde e_a$, i.e., an estimating copy only
acts on the transients. We denote by $\Gamma^{\mathrm{e}}$, $J^{\mathrm{e}}$,
$F^{\mathrm{e}}$, $\mu^{\mathrm{e}}$ and $\Gamma^{\mathrm{r}}$,
$J^{\mathrm{r}}$, $F^{\mathrm{r}}$, $\mu^{\mathrm{r}}$ the restrictions to $\Ke$
and $\Kr$, we define $K := \diag\{\kappa_aI_{q_{c(a)}}\}_{a\in\Ke}$ and
\begin{equation}
H^{\mathrm{r}} := \Gamma^{\mathrm{r}}J^{\mathrm{r}}, \quad H^{\mathrm{e}} :=
\Gamma^{\mathrm{e}}J^{\mathrm{e}}, \quad H = H^{\mathrm{r}} + H^{\mathrm{e}}.
\label{eq: Hr}
\end{equation}
The matrix $H^{\mathrm{r}}$ is the Jacobian of the \emph{regulating structure}
$\dot p = -\Gamma^{\mathrm{r}}(F^{\mathrm{r}}-F^{\mathrm{r}*})$, i.e., the
formation without the estimating copies. For edge-based controllers with one
estimating copy per edge, it is the directed version of the law
\cite{hendrickx2007directed}. With $\alpha := F^{\mathrm{e}}(p) -
F^{\mathrm{e}*} + \mu^{\mathrm{e}} - \hat\mu^{\mathrm{e}}$, the closed loop is
\begin{equation}
\begin{cases}
\dot p = -\Gamma^{\mathrm{r}}(p)\big(F^{\mathrm{r}}(p) - F^{\mathrm{r}*} +
\mu^{\mathrm{r}}\big) - \Gamma^{\mathrm{e}}(p)\alpha \\
\dot\alpha = J^{\mathrm{e}}(p)\dot p - K\alpha.
\end{cases} \label{eq: cl1}
\end{equation}

\begin{lemma}
\label{lem: equilibria}
A point $(p,\hat\mu^{\mathrm{e}})$ is an equilibrium of (\ref{eq: cl1}) if and
only if $p$ is an equilibrium of the regulating structure,
$\Gamma^{\mathrm{r}}(p)(F^{\mathrm{r}}(p)-F^{\mathrm{r}*}+\mu^{\mathrm{r}}) =
0$, and $\hat\mu^{\mathrm{e}} = F^{\mathrm{e}}(p) -
F^{\mathrm{e}*}+\mu^{\mathrm{e}}$. In particular, if $\mu^{\mathrm{r}} = 0$,
then $\mathcal{M} := \{(p,\mu^{\mathrm{e}}) : p\in\mathcal{P}^*\}$ is a manifold
of equilibria for every $\mu^{\mathrm{e}}$.
\end{lemma}
\begin{pf}
At an equilibrium $\dot p = 0$, hence $K\alpha = 0$ and $\alpha = 0$. The rest
follows from (\ref{eq: cl1}).
\qed\end{pf}

\begin{remark}
\label{rem: directed}
Lemma \ref{lem: equilibria} shows that the estimating copies do not act at the
steady state, so the compensated formation behaves as the directed version of
the law given by the regulating copies. Hence, choosing the estimating copies
amounts to choosing a directed version of the law, whose stability is the key
condition in Theorem \ref{thm: main} below; in particular, Theorem
\ref{thm: main} does not need Assumption \ref{as: nominal}, since only the
regulating structure must be stable. The redundant copies are nevertheless worth
keeping: they make the biases observable, so that the estimates calibrate the
sensors relative to each other (Remark \ref{rem: biased}), they preserve the
gradient structure of the nominal laws, which Section \ref{sec: velocity}
exploits, and all the copies act during the transients.
\end{remark}

\begin{lemma}
\label{lem: spectrum}
Let $\mu^{\mathrm{r}} = 0$. The linearization of (\ref{eq: cl1}) at a point of
$\mathcal{M}$ has the characteristic polynomial
\begin{equation}
\chi(\lambda) = \det(\lambda I + K)\det\big(\lambda I + H^{\mathrm{r}} +
\lambda\Gamma^{\mathrm{e}}(\lambda I+K)^{-1}J^{\mathrm{e}}\big).
\label{eq: charpoly}
\end{equation}
In particular, if $K = \kappa I$, the eigenvalues different from $-\kappa$ solve
$\det\big(\lambda^2I + \lambda(\kappa I + H) + \kappa H^{\mathrm{r}}\big) = 0$.
\end{lemma}
\begin{pf}
At $\mathcal{M}$ the copy errors are zero, so the derivatives of the gains do
not contribute and $\dot{\delta p} = -H^{\mathrm{r}}\delta p -
\Gamma^{\mathrm{e}}\delta\alpha$, $\dot{\delta\alpha} =
J^{\mathrm{e}}\dot{\delta p} - K\delta\alpha$. Subtracting $J^{\mathrm{e}}$
times the first block row of $\lambda I$ minus the Jacobian from the second one,
we arrive at $\left[\begin{smallmatrix}\lambda I + H^{\mathrm{r}} &
\Gamma^{\mathrm{e}}\\ -\lambda J^{\mathrm{e}} & \lambda I +
K\end{smallmatrix}\right]$, whose determinant is (\ref{eq: charpoly}) by the
Schur complement. For $K = \kappa I$ we multiply the second factor by
$(\lambda+\kappa)^{mn}$ and use (\ref{eq: Hr}).
\qed\end{pf}

\subsection{Exact compensation}

Let the columns of $U$ be an orthonormal basis of $T^\perp$ and let $A :=
U^\top H^{\mathrm{r}}U$. Since $H^{\mathrm{r}}T = 0$, the eigenvalues of
$H^{\mathrm{r}}$ are those of $A$ together with $d_T$ zeros.

\begin{theorem}
\label{thm: main}
Let $\mu$ be constant with $\mu^{\mathrm{r}}=0$.
\begin{enumerate}
\item If $\ker H^{\mathrm{r}}\neq T$, then $\mathcal{M}$ is not locally
exponentially stable for any $K$.
\item If $-H^{\mathrm{r}}$ is Hurwitz modulo $T$, let $P\succ 0$ solve $PA +
A^\top P = 2I$ and
\begin{equation}
\kappa^* := \|J^{\mathrm{e}}\Gamma^{\mathrm{e}}\| +
2\|PU^\top\Gamma^{\mathrm{e}}\|\,\|J^{\mathrm{e}}H^{\mathrm{r}}U\|,
\label{eq: kstar}
\end{equation}
evaluated at $p^*$. If $\min_a\kappa_a > \kappa^*$, then every solution
starting close to $\mathcal{M}$ converges exponentially fast to a point of
$\mathcal{M}$, i.e., the formation stops at the desired shape and
$\hat\mu^{\mathrm{e}}(t)\to\mu^{\mathrm{e}}$.
\item If $-H^{\mathrm{r}}$ has an eigenvalue with positive real part, then
$\mathcal{M}$ is unstable for a sufficiently large $\min_a\kappa_a$.
\end{enumerate}
\end{theorem}

\begin{pf}
1) If $v\in\ker H^{\mathrm{r}}\setminus T$, then $(\delta p,\delta\alpha) = (v,
0)$ is in the kernel of the linearization, whereas the tangent space of
$\mathcal{M}$ is $\{(t,0) : t\in T\}$. Hence there is a zero eigenvalue in a
direction transversal to the manifold of equilibria, which excludes the
exponential convergence.
3) Let $\varepsilon := 1/\min_a\kappa_a$ and $K = D/\varepsilon$ with a
fixed $D\succeq I$. The linearization is a singularly perturbed system whose
fast subsystem $\varepsilon\dot{\delta\alpha} = -D\delta\alpha$ is exponentially
stable and whose reduced system is $\dot{\delta p} = -H^{\mathrm{r}}\delta p$.
Then $mn$ eigenvalues converge to those of $-H^{\mathrm{r}}$ and the others go
to $-\infty$ as $\varepsilon\to 0$ \cite{kokotovic1986singular}, so an
eigenvalue converges to the open right half-plane.
2) Under 2) the eigenvalues of $A$ have positive real part, so $P$ exists. We
follow \cite{demarina2015controlling}. With $x := U^\top\delta p$, the
linearization of (\ref{eq: cl1}) at a point of $\mathcal{M}$ reads $\dot x = -Ax
- U^\top\Gamma^{\mathrm{e}}\delta\alpha$ and $\dot{\delta\alpha} =
-J^{\mathrm{e}}H^{\mathrm{r}}Ux - (J^{\mathrm{e}}\Gamma^{\mathrm{e}} +
K)\delta\alpha$, since $J^{\mathrm{e}}T = 0$. For $V := x^\top Px +
\frac{\beta}{2}\|\delta\alpha\|^2$ with $\beta :=
2\|PU^\top\Gamma^{\mathrm{e}}\|/\|J^{\mathrm{e}}H^{\mathrm{r}}U\|$, Young's
inequality and $\delta\alpha^\top K\delta\alpha\geq\min_a\kappa_a
\|\delta\alpha\|^2$, the only property of $K$ that we use, give $\dot V \leq
-\|x\|^2 - \beta(\min_a\kappa_a - \kappa^*)\|\delta\alpha\|^2$. Since $V$ is
positive definite in $(x,\delta\alpha)$, the linearization is exponentially
stable in the components transversal to $T$; hence its kernel is the tangent
space of $\mathcal{M}$ and the other eigenvalues have negative real part,
uniformly along $\mathcal{M}$ by the invariance of (\ref{eq: cl1}) under
$\mathcal{S}$. Then every solution starting close to $\mathcal{M}$ converges
exponentially fast to a point of $\mathcal{M}$ \cite{aulbach1984continuous},
where $\alpha = 0$ and $F^{\mathrm{e}}(p) = F^{\mathrm{e}*}$ imply
$\hat\mu^{\mathrm{e}} = \mu^{\mathrm{e}}$.
\qed\end{pf}

The bound (\ref{eq: kstar}) holds for every diagonal $K$, regardless of the
ratios between the gains, and is conservative, as the simulations in Section
\ref{sec: sim} show.

Let us now recover the main result in \cite{demarina2015controlling} for
constant disagreements. Consider the distance-based control with $\varphi_k =
\|z_k\|^2$ and one estimating copy per edge, held by its tail, and let $S_1$
select the tails, i.e., $s_{ik} = 1$ if $i = \mathcal{E}_k^{\text{tail}}$ and
zero otherwise. Since only the difference between the two copies of an edge
matters, we absorb the offset of the head into the target, so that $\mu_k$ is
the offset of the tail, and (\ref{eq: cl}) becomes
\begin{equation}
\dot p = -2\overline{B}D_z e - 2\overline{S}_1D_z\mu, \quad e_k = \|z_k\|^2 -
d_k^2, \label{eq: classic}
\end{equation}
where $D_z := \diag\{z_k\}$. This is the model in
\cite{demarina2015controlling}, where $S_1$ encodes the estimating agents. We
also define $S_2 := B - S_1$, which encodes the non-estimating agents, and the
rigidity matrix $R(z) := D_z^\top\overline B^\top$.

\begin{corollary}
\label{cor: tro}
Consider (\ref{eq: classic}) with an infinitesimally and minimally rigid desired
shape. Then $-H^{\mathrm{r}}$ is Hurwitz modulo $T$ if and only if
$-R(z^*)\overline{S}_2D_{z^*}$ is Hurwitz, which is the condition in
\cite{demarina2015controlling}.
\end{corollary}
\begin{pf}
We have $H^{\mathrm{r}} = 4\overline{S}_2D_{z^*}R(z^*)$, whose nonzero
eigenvalues are those of
$4R(z^*)\overline{S}_2D_{z^*}\in\R^{|\mathcal{E}|\times|\mathcal{E}|}$. Since
$R(z^*)$ has full row rank $|\mathcal{E}| = mn-d_T$, $H^{\mathrm{r}}$ has
exactly $d_T$ zero eigenvalues if and only if $R(z^*)\overline{S}_2D_{z^*}$ is
nonsingular.
\qed\end{pf}

\begin{remark}
\label{rem: biased}
With one sensor per agent, the regulating copies are biased as well. If
$\rank\Gamma^{\mathrm{r}} = mn - d_T$, Proposition \ref{pro: inconsistency}
applied to the regulating structure, together with the continuity of the
spectrum, shows that the conclusions of Theorem \ref{thm: main} persist for a
small $\mu^{\mathrm{r}}$, but the formation stops at the shape \emph{perceived
by the regulating sensors}. If, in addition, the regulating copies are not
redundant, then $F^{\mathrm{r}}(p) = F^{\mathrm{r}*} - \mu^{\mathrm{r}}$, and
the estimators converge to the biases of the estimating sensors relative to the
regulating ones, e.g., $\hat\mu_{(i,k)}\to b_i - b_j$ for range offsets. Without
an external reference, the true shape is not observable, so no distributed
scheme can do better. Similarly, the estimators also compensate static
distortions, e.g., range offsets with $\varphi_k = \|z_k\|^2$, because Lemma
\ref{lem: equilibria} only requires $\hat\mu^{\mathrm{e}}$ to follow $
\tilde e^{\mathrm{e}}$.
\end{remark}

\begin{remark}
\label{rem: gain}
The condition on $\min_a\kappa_a$ cannot be dropped for distance- and
bearing-based control. Counterexamples are easily found by choosing random
shapes, in particular thin ones, i.e., with two edges at an agent almost
aligned, for which slow estimators make the desired shape unstable; see Fig.
\ref{fig: gain}.
\end{remark}

\subsection{The linear case: displacement-based control}
In displacement-based control the coordinates decouple, so let $m = 1$. We
consider the following conditions: (C1) the two copies of an edge have the same
weight $w_k>0$; (C2) at most one copy of each edge is estimating; and (C3) the
Laplacian $L^{\mathrm{r}}$ of the regulating copies, where agent $i$ listens to
$j$ if $i$ holds a regulating copy of the edge between them, has a simple zero
eigenvalue.

\begin{theorem}
\label{thm: linear}
Consider displacement-based control satisfying (C1)--(C3) with $\mu^{\mathrm{r}}
= 0$. If $\min_k\kappa_k$ is sufficiently large, or if the graph is a star and
$\kappa_k>0$ is arbitrary, then the agents converge globally and exponentially
fast to the desired shape with zero velocity, and
$\hat\mu^{\mathrm{e}}(t)\to\mu^{\mathrm{e}}$.
\end{theorem}

\begin{pf}
The closed loop is linear and $-L^{\mathrm{r}}$ is Hurwitz modulo
$\operatorname{span}\{\mathbf{1}_n\}$ by (C3), so the first case follows from
Theorem \ref{thm: main}, and the linearity makes the convergence global. For
stars, the zero eigenvalue is simple for every gain because the matrix in
(\ref{eq: charpoly}) at $\lambda=0$ is $L^{\mathrm{r}}$; therefore, since the
eigenvalues are continuous in the gains, it suffices to exclude roots $\lambda =
j\omega$, $\omega>0$. If all the leaves regulate, each leaf satisfies $v_\ell =
w_\ell v_0/(\lambda+w_\ell)$ and the center gives $1 + \sum_\ell y_\ell/(\lambda
+ w_\ell) = 0$, where $y_\ell = w_\ell\lambda/(\lambda+\kappa_\ell)$ if the
center estimates and $y_\ell = w_\ell$ otherwise. At $\lambda = j\omega$, both
$\frac{j\omega}{(j\omega+\kappa_\ell)(j\omega+w_\ell)}$ and
$\frac{w_\ell}{j\omega+w_\ell}$ have positive real part, so there is no root.
The case in which one leaf estimates and the center regulates its edge is
analogous, with the additional term
$w_0(j\omega+\kappa_0)/(j\omega(j\omega+\kappa_0+w_0))$, whose real part is
positive.
\qed\end{pf}

\section{Choosing the estimating copies}
\label{sec: selection}
We say that the regulating copies are \emph{acyclic} if the agents can be
ordered such that every regulating copy $(i,c)$ only involves agents of
$\mathcal{V}_c$ that precede $i$, besides $i$ itself. For every agent we define
\begin{equation}
D_i := \sum_{a\in\mathcal{K}_i\cap\Kr}\Gamma_aG_a\in\R^{m\times m}, \label{eq: Di}
\end{equation}
with the gain $\Gamma_a$ of (\ref{eq: control}) and $G_a =
\partial\varphi_{c(a)}/\partial p_i$ as in Section \ref{sec: copies}.

\begin{proposition}
\label{pro: acyclic}
If the regulating copies are acyclic, then $-H^{\mathrm{r}}$ is Hurwitz modulo
$T$ if and only if the nonzero eigenvalues of every $D_i$ have positive real
part and the algebraic multiplicities of their zero eigenvalues add up to $d_T$.
For gradient laws, $D_i\succeq 0$ and the condition is $\sum_i\dim\ker D_i =
d_T$.
\end{proposition}
\begin{pf}
In the order of the agents, $H^{\mathrm{r}}$ is block lower triangular with
diagonal blocks $D_i$. Since $T\subseteq\ker H^{\mathrm{r}}$, a total
multiplicity $d_T$ of the zero eigenvalue implies $\ker H^{\mathrm{r}} = T$ with
a semisimple zero eigenvalue, and vice versa.
\qed\end{pf}

The count in Proposition \ref{pro: acyclic} gives constructive rules for the
four controllers. We call \emph{leader} the agent without regulating copies.
Since Proposition \ref{pro: acyclic} is a stability test for the directed
version of the law, known constructions of stable directed formations provide
estimating copies \cite{hendrickx2007directed,trinh2019bearing}.

\begin{corollary}[Distance]
\label{cor: distance}
In the plane, if every new agent of a Henneberg vertex addition regulates its
two new edges and the two existing agents estimate them, then $\sum_i\dim\ker
D_i = 2 + 1 + 0 + \dots = 3$. In space, with tetrahedral additions,
$3+2+1+0+\dots = 6$. This recovers the choice of the estimating agents in
\cite{demarina2015controlling}.
\end{corollary}

\begin{corollary}[Bearing]
\label{cor: bearing}
Since $D_i = \sum P_{g_a}/\|z_a\|$ has kernel
$\bigcap_a\operatorname{span}\{g_a\}$, a leader ($m$), a first follower
regulating one bearing ($1$), and followers regulating two non-parallel bearings
($0$) give $m+1 = d_T$; hence $2n-3$ edges suffice for the compensated formation
also in $\R^3$, in agreement with the directed structures in
\cite{trinh2019bearing}.
\end{corollary}

\begin{corollary}[Displacement]
\label{cor: displacement}
Since $D_i = (\sum_{a\in\mathcal{K}_i\cap\Kr}w_a)I_m$, the condition holds if
and only if exactly one agent is a leader, i.e., the regulating structure is
rooted.
\end{corollary}

\begin{corollary}[Angle]
\label{cor: angle}
In the construction of \cite{chen2021angle}, a single estimating copy at one
angle of the base triangle matches $r=1$. If agent $3$ estimates, then the
angles $\alpha_1,\alpha_2$ evolve with the Jacobian $-A$,
\begin{equation*}
A = \begin{bmatrix}\sin\alpha_1\big(\frac{1}{l_{12}}+\frac{1}{l_{13}}\big) &
-\frac{\sin\alpha_2}{l_{12}}\\ -\frac{\sin\alpha_1}{l_{12}} &
\sin\alpha_2\big(\frac{1}{l_{12}}+\frac{1}{l_{23}}\big)\end{bmatrix},
\end{equation*}
with $l_{ij}$ the side lengths, which has $\operatorname{tr}A>0$ and $\det A =
\sin\alpha_1\sin\alpha_2\big(\frac{1}{l_{12}l_{13}}+\frac{1}{l_{12}l_{23}}
+\frac{1}{l_{13}l_{23}}\big)>0$;
the followers form diagonal blocks $D_i$ that satisfy Proposition
\ref{pro: acyclic} under the conditions in \cite{chen2021angle}.
\end{corollary}

Table \ref{tab: procedure} summarizes the resulting procedure: identify the
copies, the rigid motions, and the offsets (Table \ref{tab: instances}); count
the redundancy; choose the estimating copies such that the regulating structure
satisfies Proposition \ref{pro: acyclic}; and tune the estimators fast enough.

\begin{table}[t]
\centering
\caption{The procedure instantiated: estimating copies and conditions.}
\label{tab: procedure}
\setlength{\tabcolsep}{2.5pt}
\footnotesize
\begin{tabular}{@{}llll@{}}
\toprule
Controller & Estimating copies & Gain & Previous\\
\midrule
Distance & one per edge, Henneberg & fast & \cite{demarina2015controlling}\\
Bearing & one per edge, leader-follower & fast & --\\
Displacement & one per edge, rooted & fast (any for stars) & --\\
Angle & one angle of the base & fast & --\\
\bottomrule
\end{tabular}
\end{table}

\begin{figure*}[t]
\centering
\includegraphics[width=\textwidth]{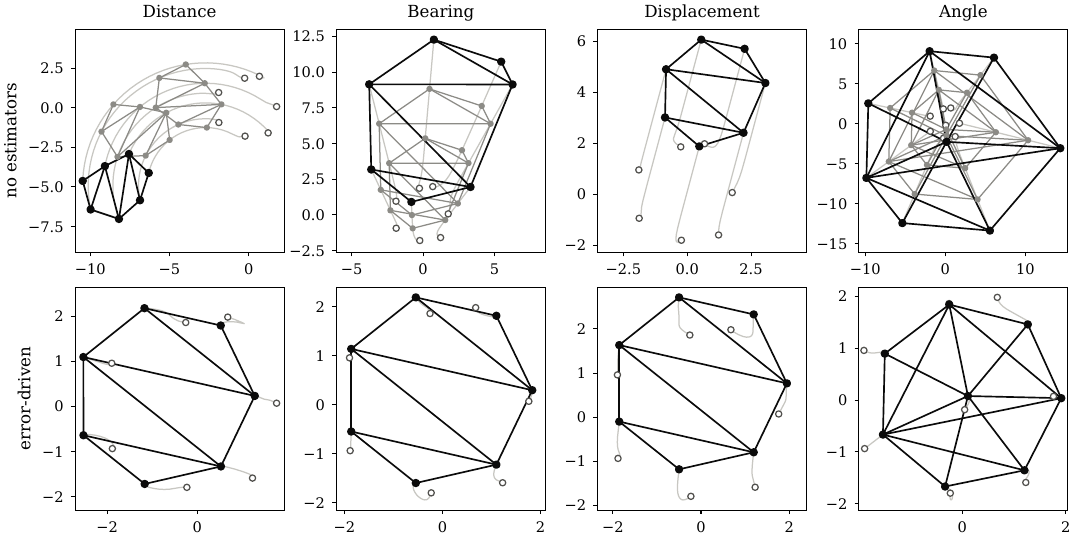}
\caption{Trajectories of the heptagonal formation with one biased agent. Top:
without estimators, during $100$ seconds ($20$ for the displacement-based
control), the formations converge to distorted shapes that keep moving; the gray
formations are snapshots at one and two thirds of the time (none for
displacement, which only translates). Bottom: with the error-driven estimators
(\ref{eq: est}), during $100$ seconds, the formations stop at the desired shape.
The open circles are the initial positions and the black formations the final
ones.}
\label{fig: traj}
\end{figure*}

\begin{figure}[t]
\centering
\includegraphics[width=\columnwidth]{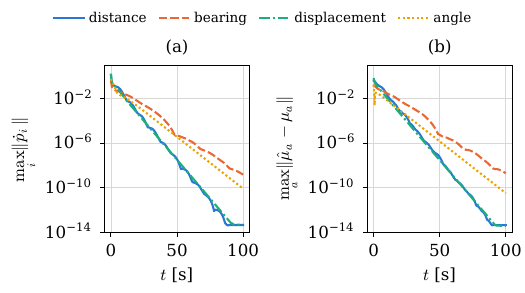}
\caption{Error-driven estimators in the simulations of Fig. \ref{fig: traj}: (a)
maximum speed of the agents and (b) maximum estimation error.}
\label{fig: conv}
\end{figure}

\begin{figure}[t]
\centering
\begin{tikzpicture}[>={Stealth[length=1.5mm]}]
\node[inner sep=0] (plot) at (0,0)
{\includegraphics[width=\columnwidth]{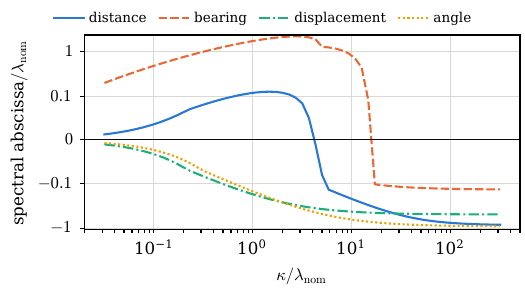}};
\node at ([yshift=-5pt]plot.south) {\small (a)};
\begin{scope}[shift={($(plot.south)+(-2.1cm,-2.1cm)$)}, scale=0.42]
\coordinate (v1) at (-0.77,-1.03);
\coordinate (v2) at (-2.39,-1.37);
\coordinate (v3) at (0.39,3.80);
\coordinate (v4) at (2.77,-1.42);
\foreach \s/\t in {v1/v2, v1/v3, v2/v3, v1/v4, v2/v4} \draw[->, thick, shorten
>=1.6pt] (\s) -- (\t);
\foreach \P in {v1,v2,v3,v4} \filldraw (\P) circle (1.4pt);
\node[above left, inner sep=1pt] at (v1) {\small $1$};
\node[left, inner sep=2pt] at (v2) {\small $2$};
\node[above, inner sep=2pt] at (v3) {\small $3$};
\node[right, inner sep=2pt] at (v4) {\small $4$};
\node at (0.2,-3.3) {\small (b)};
\end{scope}
\begin{scope}[shift={($(plot.south)+(2.1cm,-2.1cm)$)}, scale=0.42]
\coordinate (v1) at (0.24,-2.31);
\coordinate (v2) at (0.30,-0.91);
\coordinate (v3) at (-0.91,-0.28);
\coordinate (v4) at (0.38,3.49);
\foreach \s/\t in {v1/v2, v1/v3, v2/v3, v1/v4, v2/v4} \draw[->, thick, shorten
>=1.6pt] (\s) -- (\t);
\foreach \P in {v1,v2,v3,v4} \filldraw (\P) circle (1.4pt);
\node[below, inner sep=2pt] at (v1) {\small $1$};
\node[right, inner sep=2pt] at (v2) {\small $2$};
\node[left, inner sep=2pt] at (v3) {\small $3$};
\node[above, inner sep=2pt] at (v4) {\small $4$};
\node at (0.0,-3.7) {\small (c)};
\end{scope}
\end{tikzpicture}
\caption{Example with four agents and thin desired shapes, i.e., with two edges
at an agent almost aligned. (a) Largest real part of the eigenvalues of the
linearization, excluding the rigid motions, normalized by
$\lambda_{\mathrm{nom}}$, versus the gain $\kappa$ of the estimators; a positive
value means that the desired shape is unstable. (b) Desired shape and copies
for the distance-, displacement-, and angle-based controls, and (c) for the
bearing-based control; the tail of each arrow holds the estimating copy.}
\label{fig: gain}
\end{figure}

\section{Velocity-driven estimators}
\label{sec: velocity}
Consider a gradient law where all the agents of every constraint hold a copy
with the same constant weight $w_c$, e.g., the distance- and displacement-based
controls of Section \ref{sec: instances}, or the bearing-based control with the
gradient gains $\Gamma_{(i,k)} = b_{ik}P_{g_k}/\|z_k\|$, and let every $a\in\Ke$
run
\begin{equation}
\dot{\hat\mu}_a = -\gamma_a G_a(p)\,u_{i(a)}, \quad \gamma_a>0, \label{eq: est2}
\end{equation}
i.e., the agent integrates its own velocity through the gradient of its copy,
without communication.

\begin{theorem}
\label{thm: velocity}
Let $\mu$ be constant with $\mu^{\mathrm{r}}=0$. Then
\begin{equation*}
W := V(p) + \sum_{a\in\Ke}\frac{w_{c(a)}}{2\gamma_a}\|\mu_a - \hat\mu_a\|^2
\end{equation*}
satisfies $\dot W = -\|\dot p\|^2$, and every solution starting close to the
desired shape converges to an equilibrium with zero velocity, for any choice of
the estimating copies and of the gains.
\end{theorem}
\begin{pf}
With $\beta_a := \mu_a - \hat\mu_a$, we have $\dot p = -\nabla V -
\sum_{a\in\Ke}P_{i(a)}^\top G_a^\top w_{c(a)}\beta_a$, where $P_i$ extracts the
components of agent $i$. Then $\nabla V^\top\dot p = -\|\dot p\|^2 - \sum_a
w_{c(a)}\beta_a^\top G_a\dot p_{i(a)}$, which cancels with the derivative of the
second term of $W$. LaSalle's principle \cite{khalil2002nonlinear} gives $
\dot p\to 0$, and the convergence to a point follows as in
Theorem \ref{thm: main}.
\qed\end{pf}

\begin{remark}
\label{rem: bearingonly}
The bearing-only law of \cite{zhao2016bearing}, $\Gamma_{(i,k)} =
b_{ik}P_{g_k}$, is the gradient law with the state-dependent weight $w_a =
\|z_k\|$, and it is not a gradient flow in general; hence Theorem
\ref{thm: velocity} does not cover it, whereas its compensation with
error-driven estimators in Theorem \ref{thm: main} is not affected. With the
velocity-driven estimators we use the gradient gains $b_{ik}P_{g_k}/\|z_k\|$,
which also require the distances.
\end{remark}

\begin{proposition}
\label{pro: identifiability}
The formation of Theorem \ref{thm: velocity} stops at the desired shape for
every $\mu^{\mathrm{e}}$ if and only if $\im\Gamma^{\mathrm{e}}\cap\im H =
\{0\}$, which requires $\rank\Gamma^{\mathrm{e}}\leq d_T$. Otherwise, the
distorted equilibria near the desired shape form a family of dimension
$\rank\Gamma^{\mathrm{e}} - \rank(\Pi\Gamma^{\mathrm{e}})$.
\end{proposition}
\begin{pf}
The linearized equilibria satisfy $H\delta p + \Gamma^{\mathrm{e}}\delta\beta =
0$, and $\rank[H\ \Gamma^{\mathrm{e}}] = mn - d_T +
\rank(\Pi\Gamma^{\mathrm{e}})$ since $\ker\Pi = \im H$. The equilibria at the
desired shape satisfy $\delta p\in T$ and $\Gamma^{\mathrm{e}}\delta\beta = 0$,
and both sets coincide if and only if $\rank(\Pi\Gamma^{\mathrm{e}}) =
\rank\Gamma^{\mathrm{e}}$, where $\rank\Pi = d_T$.
\qed\end{pf}

In other words, the collective motion carries at most $d_T$ pieces of
information about the biases. For gradient laws $\im H = T^\perp$, so the
condition means that no combination of the estimating forces
$\Gamma^{\mathrm{e}}\beta$ has zero total force and zero total torque (and zero
scaling component).

\begin{corollary}
\label{cor: velocity}
For the distance-based triangle with one estimating copy per edge, at either of
its agents, three forces along the edges with zero total force are $c\,z_k$ for
a common $c$, with the edges oriented around the triangle, and their total
torque is $2c$ times the area of the triangle, whichever agent holds the copy;
hence the condition holds and the desired shape is recovered, as observed for
triangles and tetrahedra with second-order agents in \cite{demarina2018taming}.
For $n\geq 4$ in the plane, with one estimating copy per edge, distance- and
bearing-based formations stop at distorted shapes. For displacement-based
control, the desired shape is recovered if and only if a single agent holds all
the estimating copies, e.g., the center of a star.
\end{corollary}

\section{Simulations}
\label{sec: sim}
We consider $n=7$ agents whose desired configuration is a regular heptagon of
radius $2$, with $p_i^* = 2(\cos\theta_i, \sin\theta_i)$ and $\theta_i =
2(i-1)\pi/7$ for $i\in\{1,\dots,7\}$. The edge-based controllers use the
perimeter and the diagonals $\{1,3\},\{1,4\},\{4,7\},\{5,7\}$, with one
estimating copy per edge, held by the tail of the arrow in Fig.
\ref{fig: copies}(a): in every edge, the agent that comes first in the order
$1,4,3,2,7,5,6$ of Section \ref{sec: selection} estimates, as in Corollaries
\ref{cor: distance}--\ref{cor: displacement}. The diagonals of agent $1$ are on
one side, since for symmetric neighbors the twist (\ref{eq: twist}) of the
distance-based control has no rotation. The angle-based controller needs an
agent $8$ at the center, since the follower conditions in \cite{chen2021angle}
cannot be met with the vertices of the heptagon alone; Fig. \ref{fig: copies}(b)
shows its copies, with the base triangle $\{1,3,5\}$. Only the base angle at
agent $1$ is estimating, as in Corollary \ref{cor: angle}. We bias the sensor of
agent $1$, whose copies are all estimating in the four controllers, so that the
desired shape can be recovered exactly: a range offset of $0.4$ for the
distance-based control with $\varphi_k = \|z_k\|$, a heading offset of $10$
degrees for the bearing- and displacement-based controls, and an angle offset of
$10$ degrees for the angle-based control. By Remark \ref{rem: biased}, biases in
the other sensors would only move the final shape to the one perceived by the
regulating sensors. We set $\kappa_a = 2$ and the same initial positions for all
the controllers.

Figure \ref{fig: traj} shows the trajectories. Without estimators, the four
formations converge to distorted heptagons that keep moving as predicted by
Proposition \ref{pro: inconsistency}: the distance-based formation rotates about
a fixed point, the bearing-based formation drifts while expanding, the
displacement-based formation drifts, and the angle-based formation expands. The
latter does not rotate since the agents of the base triangle move along their
bisectors, so the formation scales about the incenter of that triangle. With the
error-driven estimators, the four formations stop at the desired shape, and Fig.
\ref{fig: conv} shows the exponential convergence predicted by Theorem
\ref{thm: main}.

Since the linearization of (\ref{eq: cl1}) only depends on $p^*$, the copies,
and the gains, the admissible gains can be computed offline from the roots of
(\ref{eq: charpoly}). Let $\lambda_{\mathrm{nom}}$ be the smallest real part of
the nonzero eigenvalues of $H$. On the heptagon, the linearization of the four
controllers is stable for every tested common gain $\kappa_a = \kappa$ from
$0.03\lambda_{\mathrm{nom}}$ to $300\lambda_{\mathrm{nom}}$, so the gains above
are not critical. 

Fast estimators are needed for less regular shapes, as Fig.
\ref{fig: gain} shows for four agents with the edges
$\{1,2\},\{1,3\},\{2,3\},\{1,4\},\{2,4\}$, the estimating copies for the order
$1,2,3,4$, and $\kappa_a = \kappa$. We take the thin desired shapes (Remark
\ref{rem: gain}) of Fig. \ref{fig: gain}(b) and (c). For the distance-based
control, the desired shape is unstable for $\kappa$ below about
$4\lambda_{\mathrm{nom}}$, and for the bearing-based control below about
$16\lambda_{\mathrm{nom}}$. With the positions of Fig. \ref{fig: gain}(b), the
displacement-based control and the angle-based control, with the base triangle
$\{1,2,3\}$, the estimating copy at agent $1$, and the angles $\angle 2\,4\,1$
and $\angle 1\,4\,3$ at agent $4$, are stable for all the tested gains. In all these
examples, the estimate (\ref{eq: kstar}) is much larger than needed, since it is
a sufficient condition from a particular Lyapunov function; e.g., $\|P\|$ is at
least the inverse of the smallest real part of the nonzero eigenvalues of
$H^{\mathrm{r}}$, which is small for thin shapes.

\begin{figure}[t]
\centering
\includegraphics[width=\columnwidth]{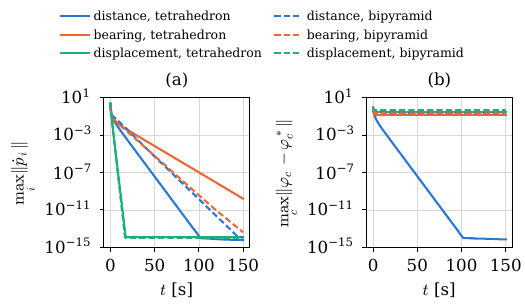}
\caption{Velocity-driven estimators in space for the tetrahedron and the
triangular bipyramid, with the gradient gains for the bearing-based control: (a)
maximum speed of the agents and (b) maximum error of the constraints with
respect to the desired shape.}
\label{fig: 3d}
\end{figure}

\begin{figure*}[t]
\centering
\includegraphics[width=\textwidth]{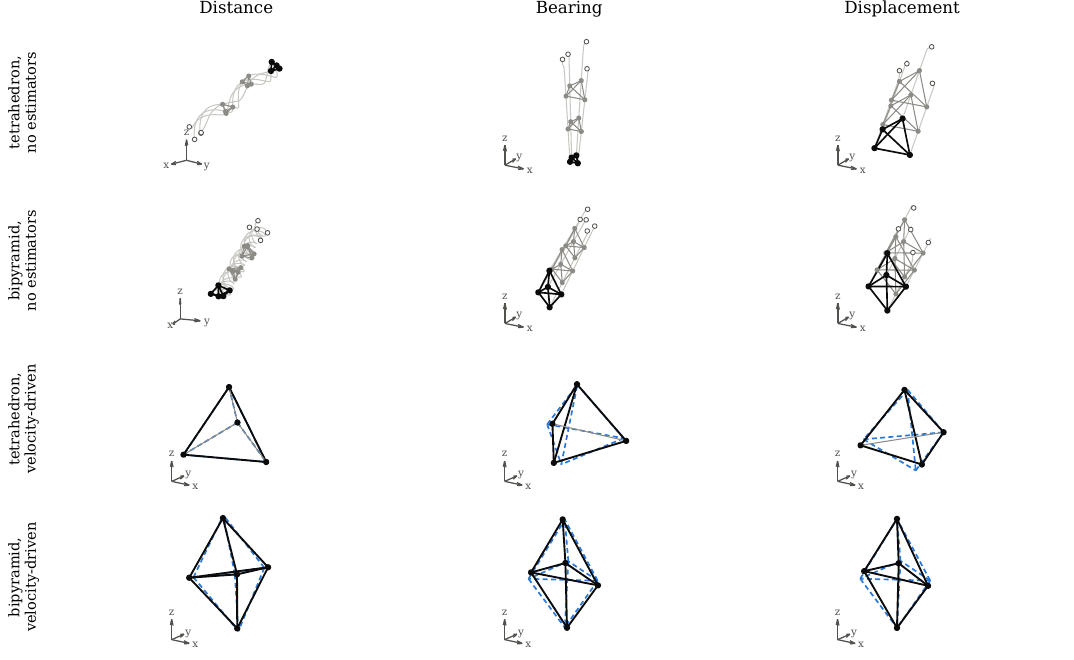}
\caption{Formations in space. First and second rows: without estimators during
$300$, $60$, and $20$ seconds for the distance-, bearing-, and
displacement-based controls (open circles: initial positions; gray: snapshots at
one and two thirds of the time; black: final formations). Third and fourth rows:
final shapes with the velocity-driven estimators (black); only the
distance-based tetrahedron reaches the desired shape (dashed blue), as predicted
by Proposition \ref{pro: identifiability}, whereas the other formations are
distorted. The bearing-based column uses the bearing-only law without estimators
and the gradient gains with the velocity-driven estimators.}
\label{fig: 3dviews}
\end{figure*}

Finally, we test Theorem \ref{thm: velocity} in space with a regular tetrahedron
and a triangular bipyramid, i.e., two regular tetrahedra sharing a face, with
edges of length $2$ and the estimating copies for the orders $1,2,3,4$ and
$1,2,3,4,5$. For the bearing-based control we use the gradient gains of Remark
\ref{rem: bearingonly} with the velocity-driven estimators, and the bearing-only
law without estimators. We take the regulating copies as reference,
$\mu^{\mathrm{r}} = 0$, so that the offsets of the estimating copies are
relative to the regulating ones (Remark \ref{rem: biased}), and we draw their
components uniformly from $[-0.2,0.2]$. With the velocity-driven estimators
(\ref{eq: est2}) and $\gamma_a = 2$, the six formations stop, as Fig.
\ref{fig: 3d}(a) shows. Only the distance-based tetrahedron stops at the desired
shape, see Fig. \ref{fig: 3d}(b): its six estimating forces have independent
total forces and torques, so $\rank\Gamma^{\mathrm{e}} = d_T = 6$ and the
condition of Proposition \ref{pro: identifiability} holds, whereas
$\rank\Gamma^{\mathrm{e}} > d_T$ in the other five cases. Figure
\ref{fig: 3dviews} shows the trajectories without estimators, i.e., screw
motions for the distance-based control, drifts with a change of scale for the
bearing-based control, and drifts for the displacement-based control, as
predicted by Proposition \ref{pro: inconsistency}, and the final shapes with the
velocity-driven estimators. The bearing-based tetrahedron has a negative scaling
motion, so it shrinks and collapses to a point after about $90$ seconds
(Corollary \ref{cor: classical}), an additional danger of bearing-based control
under inconsistent measurements. With the error-driven estimators, the six
formations recover the desired shape.

\section{Conclusions}
\label{sec: conc}
We have presented a feature-agnostic theory of inconsistent measurements, and
of their compensation, in distributed formation control. By looking at the
copies of the constraints that each agent measures with its own sensor, we have
identified the redundancy of the copies as the origin of the undesired motions,
which come from sensors that disagree and not from inaccurate ones, and as what
makes the biases observable. We have shown that
error-driven estimators, which do not require communication, compensate the
biases when the regulating structure that remains after removing the estimating
copies is stable and the estimators are fast enough. We have given a
constructive rule to choose the estimating copies, which recovers the
existing results for distance-based formations and extends them to bearing-,
displacement-, and angle-based formations. Finally, we have shown that
velocity-driven estimators always stop the formation but can only identify as
many biases as rigid motions. The results hold for initial conditions close to
the desired shape, except for displacement-based control, where they are
global, and consider single-integrator agents and constant or static biases that
enter through the measured features, while misalignments that only rotate the
control action of the distance- and angle-based laws need no compensation
(Remark \ref{rem: scope}); the formation stops at the shape perceived by the
regulating sensors. Future work includes
proving the gain independence for arbitrary displacement-based formations,
second-order agents, and time-varying biases.

\IEEEtriggeratref{11}
\bibliographystyle{IEEEtran}
\bibliography{refs}

\end{document}